\documentclass[fleqn,usenatbib]{mnras}
\usepackage{newtxtext,newtxmath}
\usepackage[T1]{fontenc}
\DeclareRobustCommand{\VAN}[3]{#2}
\let\VANthebibliography\thebibliography
\def\thebibliography{\DeclareRobustCommand{\VAN}[3]{##3}\VANthebibliography}
\usepackage{graphicx}
\usepackage{amsmath}
\usepackage{booktabs}
\usepackage{xcolor}
\newcommand{\rev}[1]{{\color{black}#1}}
\newcommand{\Rj}{R_{\rm j}}
\newcommand{\Rv}{R_{\rm v}}
\newcommand{\dd}{\mathrm{d}}
\title[Wavenumber selection in Saturn-like jets]{Azimuthal wavenumber selection in Saturn-like polar jets:\\ scaling with jet width and modification by a polar vortex}
\author[S. Furusawa]{
Shun Furusawa,$^{1,2}$\thanks{E-mail: furusawa@kanto-gakuin.ac.jp}
\\
$^{1}$College of Science and Engineering, Kanto Gakuin University,
1-50-1 Mutsuurahigashi, Kanazawa Ward, Yokohama, Kanagawa 236-0037, Japan\\
$^{2}$Interdisciplinary Theoretical and Mathematical Sciences Program (iTHEMS), RIKEN,
Wako, Saitama 351-0198, Japan
}
\pubyear{2026}
\begin{document}
\label{firstpage}
\pagerange{\pageref{firstpage}--\pageref{lastpage}}
\maketitle
\begin{abstract}
Polygonal patterns in planetary polar atmospheres motivate a quantitative understanding of azimuthal wavenumber selection in jet--vortex systems. We examine the linear barotropic instability of an idealised axisymmetric annular jet in the presence of a polar vortex. The jet is represented by a Gaussian velocity profile and the polar vortex by a smooth, independently adjustable circulation profile. A viscous normal-mode eigenvalue problem is solved by Chebyshev collocation. Parameter scans identify regimes in which azimuthal wavenumbers $m=6$ and $m=10$ are the fastest-growing modes. At fixed vortex parameters, the selected wavenumber rises approximately in proportion to the inverse jet width, with $m\,L/\Rj$ nearly constant over the scanned range. Across six vortex configurations, the dimensionless coefficient varies systematically, from approximately $0.53$ to $0.64$ in the restricted range $10\leq\Rj/L\leq17$. This variation correlates strongly with the vortex contribution to the local shear at the jet centre. Representative convergence tests at three radial resolutions preserve the selected wavenumber in all 18 tested cases. In two representative sixfold and tenfold cases, varying the effective viscosity from zero to $10^5\,\mathrm{m^2\,s^{-1}}$ does not change the preferred mode. These findings provide a quantitative framework for understanding how jet width and polar-vortex circulation jointly influence linear azimuthal mode selection, motivating future nonlinear studies of polygonal patterns in planetary atmospheres.
\end{abstract}

\section{Introduction}
Saturn's north-polar hexagon provides a striking example of large-scale azimuthal wave selection in a planetary atmosphere. The approximately six-sided cloud pattern follows a strong circumpolar eastward jet and has persisted over several decades, despite pronounced seasonal changes \citep{Allison1990,Sanchez2014}. More recently, \citet{SanchezLavega2026} reported a decagonal wave around Saturn's south pole, based on ground-based and Hubble Space Telescope observations. This observation provides a direct motivation to consider why related planetary jets may favour different azimuthal symmetries, particularly $m=6$ and $m=10$. The observations also point to possible roles for jet curvature and nearby vortices, although the origin and evolution of the southern decagon remain open questions. These morphological differences motivate two related but distinct questions: which azimuthal wavenumber is preferentially excited by a background flow, and how a finite-amplitude pattern subsequently persists.

An early explanation interpreted the hexagon as a stationary Rossby wave associated with the polar jet \citep{Allison1990}. Barotropic-instability interpretations were subsequently investigated using laboratory experiments and linear calculations. \citet{Barbosa2010} found that a Saturn-like jet could favour a range of azimuthal modes and that nonlinear equilibration in rotating-tank experiments could produce polygonal flows. In simulations using the Explicit Planetary Isentropic-Coordinate (EPIC) atmospheric model, \citet{Morales2011} showed that polar-jet instabilities could generate polygonal vortex streets; importantly for the present study, they identified the curvature of the jet velocity profile as a major control on the dominant wavenumber. Later simulations showed that shallow jets with appropriate vertical structure could equilibrate as meanders with a morphology and propagation speed closer to those observed \citep{Morales2015}.

The role of the polar vortex has also been investigated explicitly. \citet{Rostami2017} compared jet-only and jet-plus-vortex configurations in a rotating shallow-water model, identified regions of parameter space where the fastest-growing disturbance has azimuthal wavenumber six, and found that inclusion of the polar vortex was important for producing a long-lived hexagon-like structure in their nonlinear simulations. Observationally informed instability calculations have likewise recovered a dominant barotropic wavenumber-six mode \citep{Antunano2018}. These studies have demonstrated the influence of jet shape on wavenumber selection and the dynamical importance of the polar vortex.

\rev{\citet{Niino1984} investigated rotating shear layers and jets, demonstrating the importance of internal viscosity and Ekman friction in determining critical conditions and wavenumbers. \citet{Sommeria1989} related the characteristic wavelength of azimuthal waves to the jet width.}

A complementary question is whether the dependence of the \emph{linearly selected} azimuthal wavenumber on jet width can be expressed as a compact nondimensional relation that remains useful when the vortex profile is varied independently. Rather than attempting a new nonlinear reproduction of the observed hexagon, we therefore consider a deliberately idealised barotropic jet--vortex model and systematically vary the Gaussian jet width, vortex radius and vortex amplitude. \rev{Let $R_{\rm j}$ and $L$ denote the jet radius and Gaussian standard-deviation width, $U_0$ the jet amplitude, and $R_{\rm v}$ and $V_0$ the vortex radius and amplitude.} We test whether the fastest-growing wavenumber approximately obeys
\begin{equation}
 m_*\simeq C(b,c)\frac{R_{\rm j}}{L},\qquad
 b=\frac{R_{\rm v}}{R_{\rm j}},\quad c=\frac{V_0}{U_0},
\end{equation}
and examine whether changes in the coefficient $C$ correlate with the local shear and vorticity-gradient structure of the prescribed background circulation. We also quantify the numerical robustness of representative mode selections and use the perturbation energy budget to characterise energy extraction from the mean flow.

We identify an empirical dimensionless scaling of the preferred linear wavenumber with jet width and quantify its systematic variation with polar-vortex parameters. The variation is strongly correlated with the vortex contribution to the local shear at the jet centre.
In particular, our idealised polar-plane model omits stratification, spherical effects and nonlinear equilibration; its results should not be interpreted as a prediction of the persistence or observational identification of a ten-sided Saturnian feature. Section~2 describes the model and eigenvalue method, Section~3 presents the mode-selection and scaling results, and Sections~4--5 discuss their interpretation and limitations.

\section{Model and numerical method}
\subsection{Background circulation}
We work in a planar polar coordinate system $(r,\phi)$ \rev{in a frame rotating with the planetary interior} and prescribe an axisymmetric azimuthal velocity
\begin{equation}
 V(r)=U_0\exp\left[-\frac{(r-\Rj)^2}{2L^2}\right]+V_0\frac{r}{\Rv}\exp\left[\frac12\left(1-\frac{r^2}{\Rv^2}\right)\right].
 \label{eq:background}
\end{equation}
Here $\Rj$ is the jet radius, $L$ is the Gaussian standard-deviation width, $U_0$ is the jet amplitude, and $\Rv,V_0$ describe the vortex radius and amplitude. We define
\begin{equation}
 a=\frac{\Rj}{L},\qquad b=\frac{\Rv}{\Rj},\qquad c=\frac{V_0}{U_0}.
\end{equation}
Unless otherwise specified, $\Rj=8.5\times10^6\,\mathrm{m}$, $U_0=110\,\mathrm{m\,s^{-1}}$, $\nu=10^5\,\mathrm{m^2\,s^{-1}}$, and $r\in[4\times10^5,1.8\times10^7]\,\mathrm{m}$. \rev{The parameters are chosen to represent idealised Saturn-like polar jets. We hold the background circulation fixed during the stability analysis, assuming an implicit maintaining force or quasi-steady evolution. The baseline model uses a planar geometry, constant planetary vorticity and an effective viscosity.}

\rev{Only the spatial variation of planetary vorticity enters the non-divergent vorticity equation. Its effect is examined in Section~\ref{sec:beta}.}

\begin{figure}\centering\includegraphics[width=1.1\linewidth]{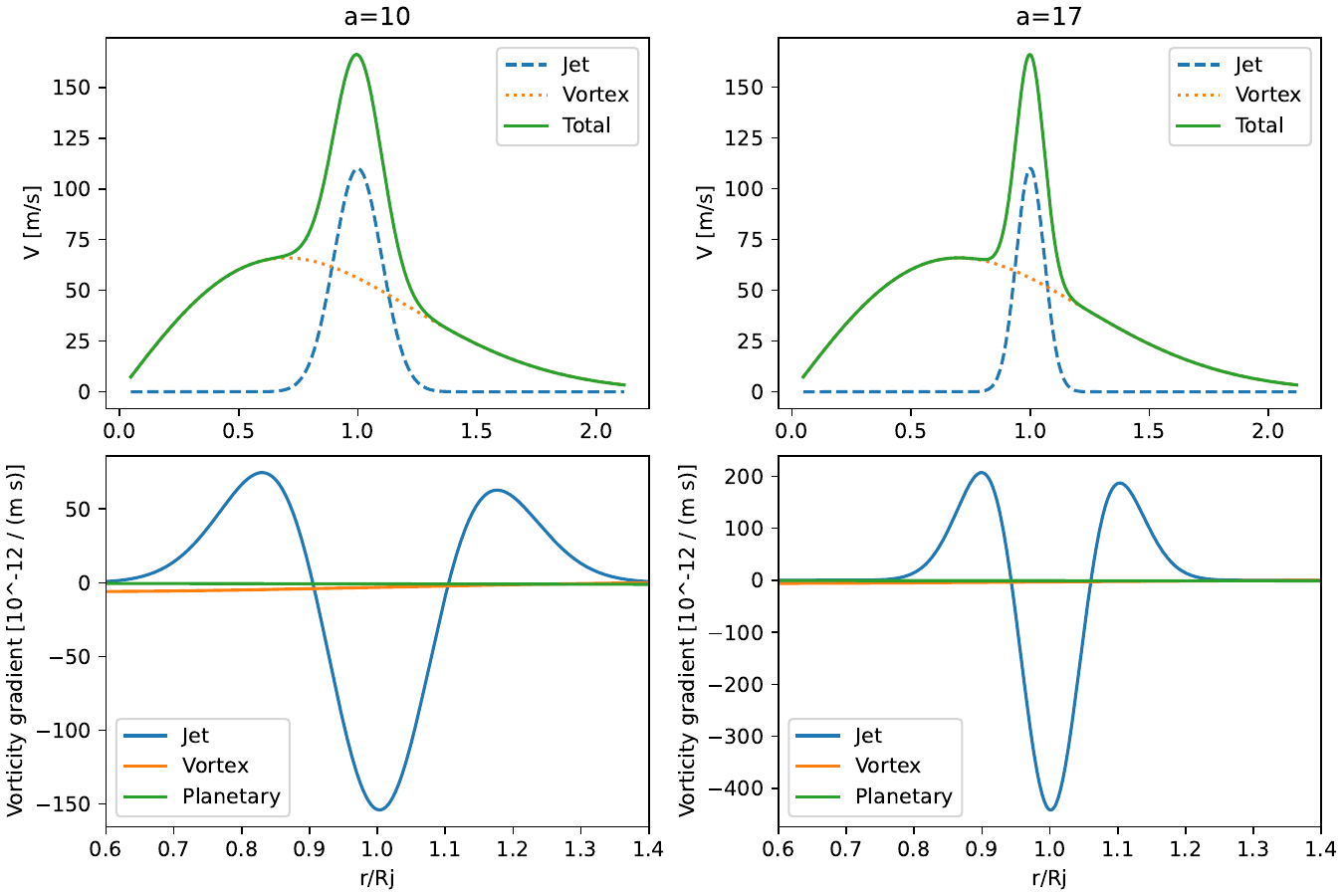}\caption{\color{black}Representative radial profiles of the jet, vortex and total azimuthal velocity (top), and the separate jet, vortex and planetary vorticity gradients (bottom). The planetary contribution is described in Section~\ref{sec:beta}.}\label{fig:background_profiles}\end{figure}

\rev{Figure~\ref{fig:background_profiles} shows representative radial profiles of the background azimuthal velocity and the separate contributions to the vorticity gradient.}

\subsection{Linear eigenvalue problem}
\rev{We follow the classical framework of barotropic instability (e.g. \citealt{Niino1984}).}
Using the streamfunction convention $u_r=r^{-1}\partial_\phi\psi$ and $u_\phi=-\partial_r\psi$, the background relative vorticity is
\begin{equation}
 \zeta_0=\frac1r\frac{\dd(rV)}{\dd r}.
\end{equation}
For disturbances $\psi'=\hat\psi(r)\exp[\mathrm{i}(m\phi-\omega t)]$, define
\begin{equation}
 \mathcal L_m=\frac{\dd^2}{\dd r^2}+\frac1r\frac{\dd}{\dd r}-\frac{m^2}{r^2}.
\end{equation}
\rev{Writing $\delta\zeta=-\nabla^2\psi^{\prime}$ for the perturbation vorticity, the linearised equation is}
{\color{black}\begin{equation*}(\partial_t+V/r\,\partial_\phi)\delta\zeta+\delta u_r\,\dd\zeta_0/\dd r=\nu\nabla^2\delta\zeta.\end{equation*}}
\rev{A prime on a background quantity denotes a radial derivative.} The normal-mode equation becomes
\begin{equation}
 \omega\mathcal L_m\hat\psi=\frac{mV}{r}\mathcal L_m\hat\psi-\frac mr\zeta_0'\hat\psi+\mathrm{i}\nu\mathcal L_m^2\hat\psi.
 \label{eq:eigen}
\end{equation}
The growth rate is $\gamma=\operatorname{Im}\omega$; positive $\gamma$ indicates instability. The viscous sign is chosen so that disturbances decay in the absence of background flow. At both radial boundaries we impose $\hat\psi=0$ and $\mathcal L_m\hat\psi=0$ (a Navier-type vorticity boundary condition). The Chebyshev--Gauss--Lobatto implementation retains interior streamfunction values and, when applying the Laplacian twice, extends the intermediate Laplacian field with zero endpoint values. The inner boundary is at finite radius rather than at the pole\rev{; representative sensitivity tests are described in Section~\ref{sec:beta}.} For each parameter combination, the eigenvalue with the largest imaginary part is selected for each integer $m$, and the fastest-growing $m$ is recorded. The baseline scans use 128 interior radial points; convergence checks employ 192 and 256 points.

\rev{The six-series scan retains finite eigenvalues with $|\omega|<10^{-2}\,\mathrm{s^{-1}}$, whereas the phase-map scan retains all finite eigenvalues. The cutoff does not affect the maximum growth rates or the dominant wavenumbers in any of the six-series calculations.}

\section{Results}
\subsection{Mode-selection regimes}
\begin{figure}\centering\includegraphics[width=\linewidth]{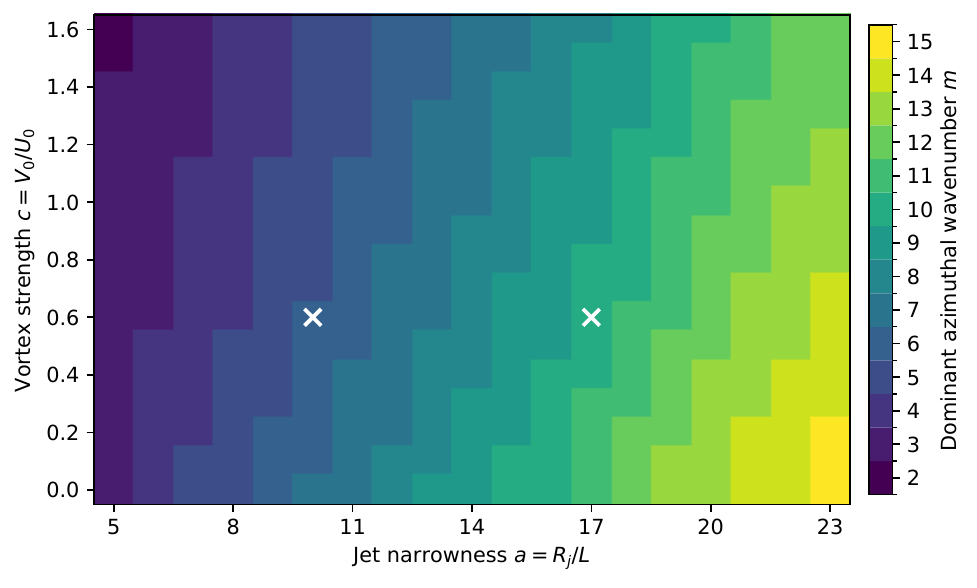}\caption{Dominant azimuthal wavenumber across the scanned jet-width and vortex-strength parameters as functions of $a=R_{\rm j}/L$ and $c=V_0/U_0$ at fixed $b=R_{\rm v}/R_{\rm j}=0.70$. The phase-map survey searches $2\leq m\leq30$, distinct from the six-series scaling scan ($3\leq m\leq16$). Colours indicate the fastest-growing integer $m$ from the underlying survey (Chebyshev $N=128$, $\nu=10^5\,\mathrm{m^2\,s^{-1}}$); individual transition boundaries should not be interpreted as exact without local convergence tests.}\label{fig:phase}\end{figure}

The parameter survey yields different dominant azimuthal wavenumbers as the jet width and vortex strength are varied (Fig.~\ref{fig:phase}). In particular, the parameter combinations $(a,b,c)=(10,0.70,0.6)$ and $(17,0.70,0.6)$ produce representative $m=6$ and $m=10$ fastest-growing modes, respectively. These examples demonstrate linear selection, not the dynamical stability of a finite-amplitude polygon.

\subsection{Dependence on jet width}
\begin{figure}\centering\includegraphics[width=\linewidth]{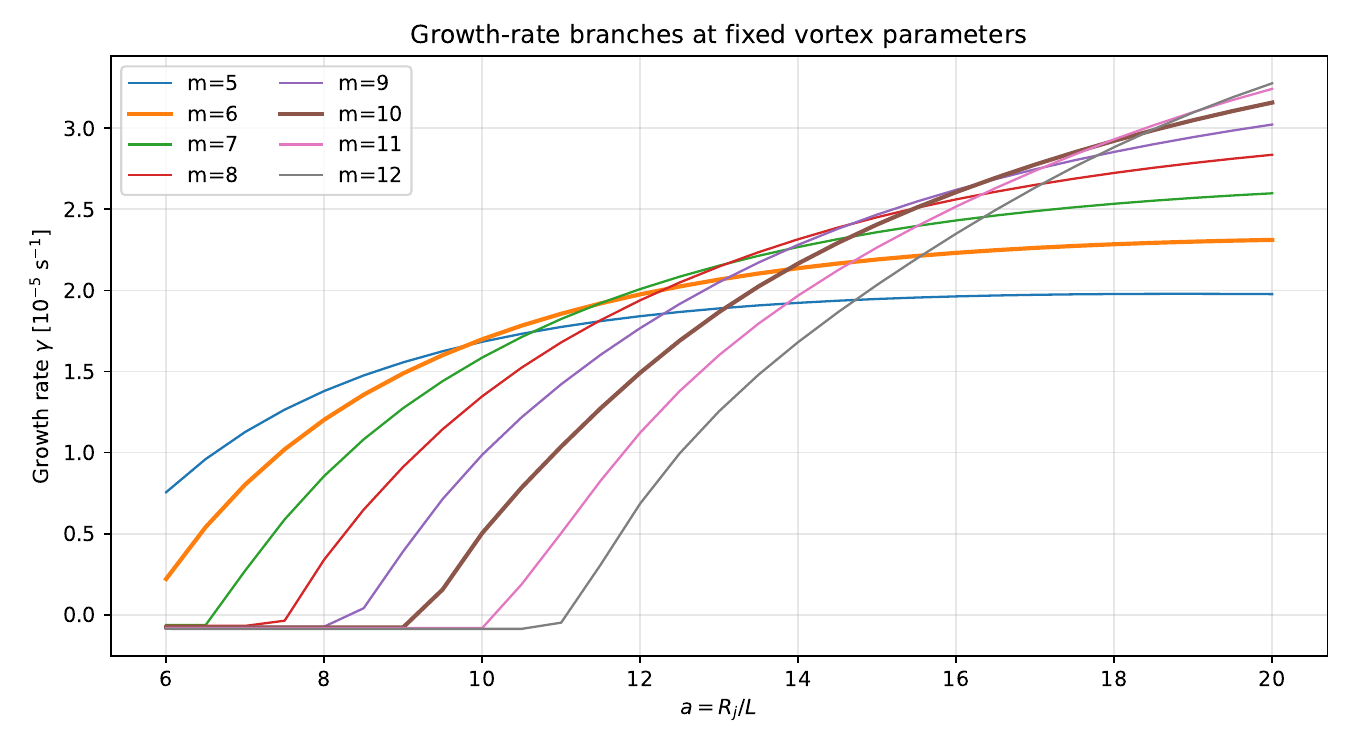}\caption{Growth-rate branches for neighbouring azimuthal wavenumbers as the inverse jet width $a$ is varied at fixed $b=0.7$, $c=0.6$.}\label{fig:branches}\end{figure}

At fixed $b=0.7$ and $c=0.6$, increasing $a=\Rj/L$ (narrowing the jet) produces a sequence of fastest-growing modes, from low $m$ at broad widths to higher $m$ at narrow widths (Fig.~\ref{fig:branches}). The $m=6$ and $m=10$ branches dominate in different portions of the width scan. The discrete steps arise because the allowed azimuthal wavenumber is integer-valued.

\begin{figure}\centering\includegraphics[width=1.1\linewidth]{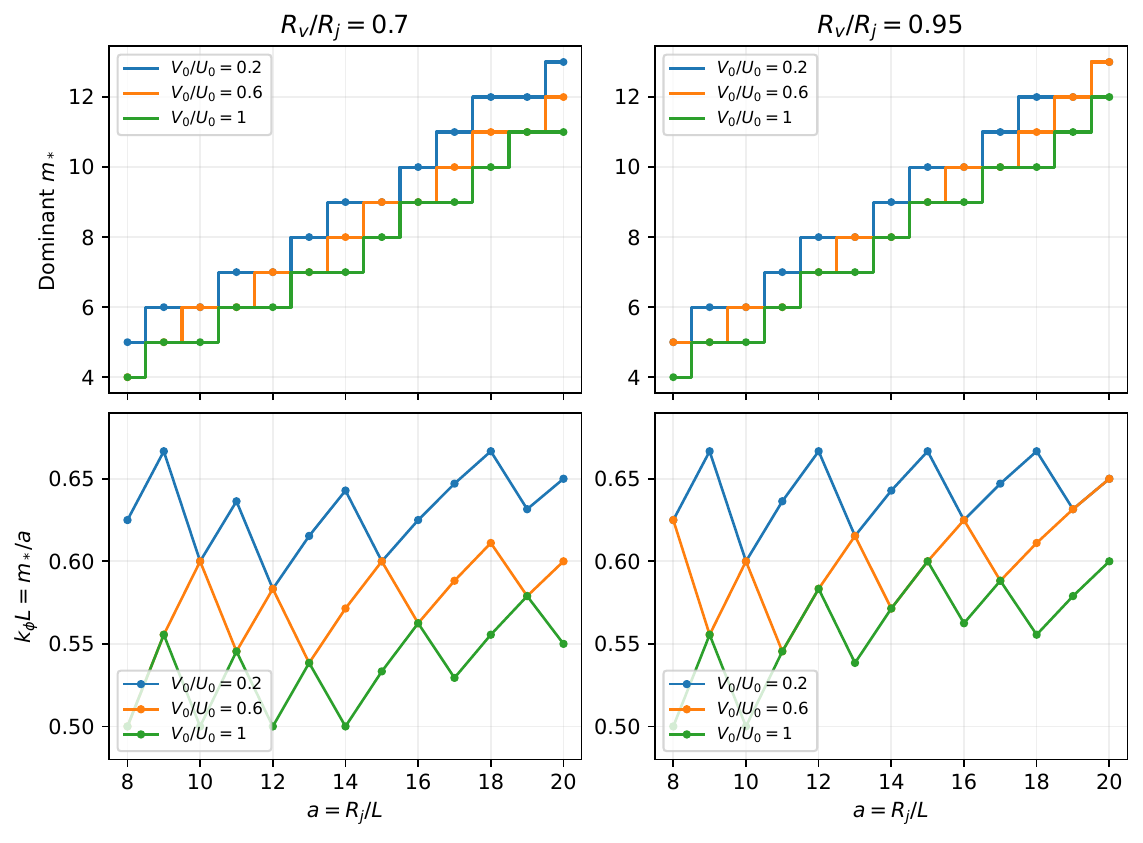}\caption{Six-series comparison of selected azimuthal wavenumber and dimensionless wavenumber $m/a$ as functions of inverse jet width. Left and right columns correspond to different vortex radii.}\label{fig:six}\end{figure}

A natural nondimensional measure of the preferred azimuthal wavelength is
\begin{equation}
 k_\phi L=\frac{mL}{\Rj}=\frac{m}{a},\qquad\frac{\lambda_\phi}{L}=\frac{2\pi}{k_\phi L}.
 \label{eq:scaling}
\end{equation}
The six-series survey considers $b\in\{0.70,0.95\}$ and $c\in\{0.2,0.6,1.0\}$, with $a=8,9,\ldots,20$ and $m=3,\ldots,16$. Within the restricted range $a=10,\ldots,17$, the average $m/a$ for each series lies between approximately $0.526$ and $0.637$ (Fig.~\ref{fig:six}). Thus the dominant wavelength is of order ten Gaussian jet widths, with a coefficient that depends on vortex properties.

\begin{table}\centering\caption{Mean dimensionless selected wavenumber $C=\langle m/a\rangle$ and sample standard deviation for $a=10,\ldots,17$ (eight values per series; baseline $N=128$).}\label{tab:coeff}\begin{tabular}{cccc}\toprule $b$ & $c$ & $C$ & SD \\ \midrule 0.70 & 0.2 & 0.619 & 0.023 \\ 0.70 & 0.6 & 0.574 & 0.023 \\ 0.70 & 1.0 & 0.526 & 0.024 \\ 0.95 & 0.2 & 0.637 & 0.024 \\ 0.95 & 0.6 & 0.591 & 0.025 \\ 0.95 & 1.0 & 0.561 & 0.032 \\ \bottomrule\end{tabular}\end{table}

\subsection{Modification by the polar vortex}
\begin{figure}\centering\includegraphics[width=.8\linewidth]{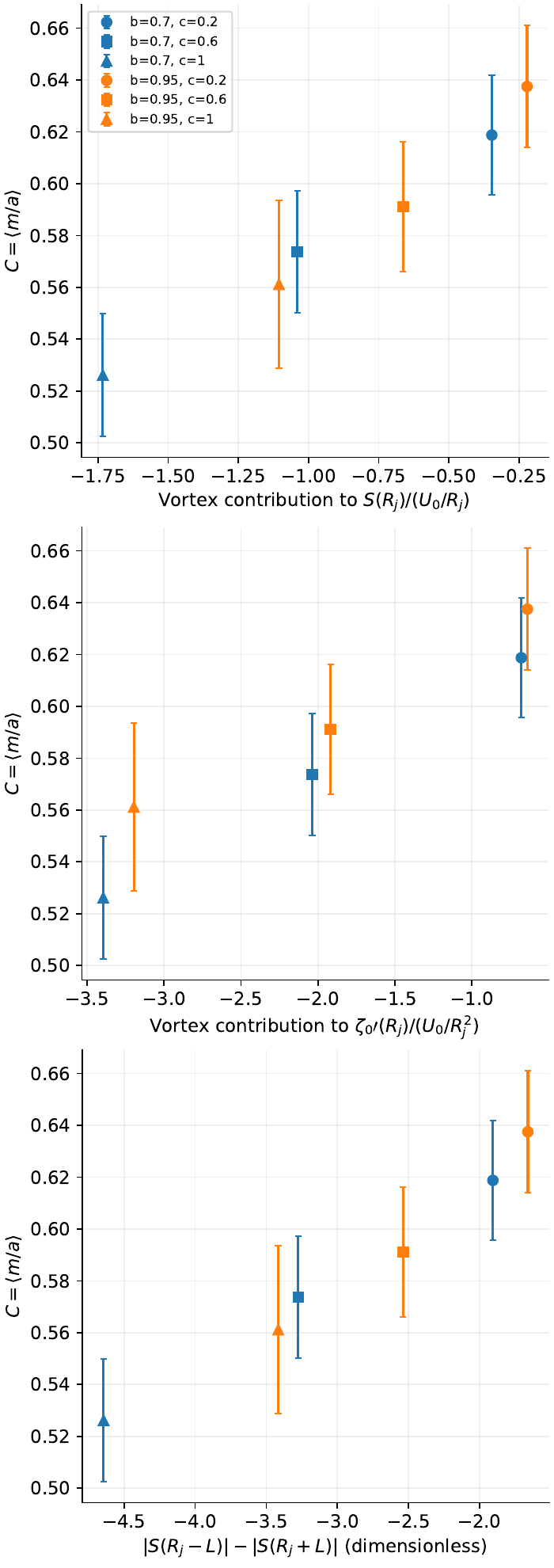}\caption{Comparison of the six series-mean scaling coefficients with local shear, vorticity-gradient, and shear-asymmetry diagnostics. These are correlations, not causal tests.}\label{fig:corr}\end{figure}

The local shear of the background flow \rev{is defined as}
\begin{equation}
 S(r)=\rev{r\frac{\dd}{\dd r}\left(\frac{V}{r}\right)=}\frac{\dd V}{\dd r}-\frac{V}{r}.
\end{equation}
\rev{It vanishes for solid-body rotation.}
At the jet centre, the contribution from the vortex alone has the analytical form
\begin{equation}
 S_{\rm v}^*\equiv\frac{\Rj}{U_0}S_{\rm vortex}(\Rj)
 =-\frac{c}{b^3}\exp\left[\frac12\left(1-b^{-2}\right)\right].
 \label{eq:shear}
\end{equation}
Across the six series, the mean scaling coefficient $C$ correlates with $S_{\rm v}^*$ (Pearson correlation coefficient $r\simeq0.990$), as shown in Fig.~\ref{fig:corr}. A descriptive linear fit gives
\begin{equation}
 C\simeq0.6453+0.07118\,S_{\rm v}^*.
 \label{eq:fit}
\end{equation}
This relation is empirical, is based on only six series means, and is not an independent physical dispersion relation. In particular, varying the vortex parameters changes the entire radial structure of the background flow; the correlation does not establish that the local shear alone controls the selected mode.

\subsection{Numerical convergence and energy transfer}
For the six $(b,c)$ pairs, the representative inverse widths $a=10,14,17$ were examined at $N=128,192,256$ (18 cases). The dominant azimuthal wavenumber is unchanged among these resolutions for all 18 cases; the relative difference in its growth rate between $N=192$ and 256 does not exceed $6.2\times10^{-6}$. At $N=256$, the dominant mode and nearby competitors were checked, rather than the entire $m=3$--16 range. One near-transition case, $(a,b,c)=(10,0.95,1.0)$, has a particularly small separation between the first and second growth rates. These tests support the robustness of representative selections but do not prove convergence at every point of the full scan.

\begin{figure}\centering\includegraphics[width=1.1\linewidth]{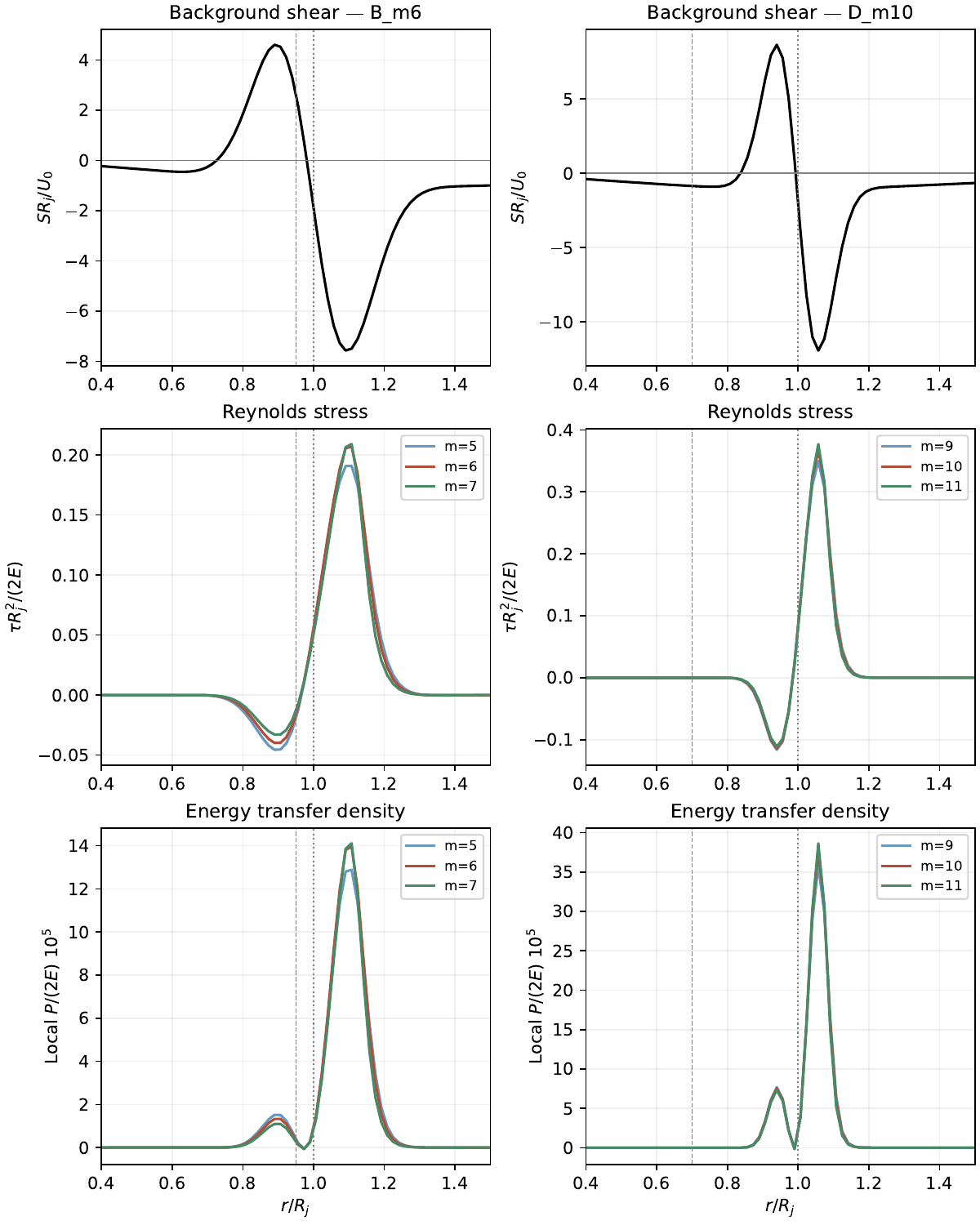}\caption{
Background shear (top), Reynolds stress (middle), and mean-shear energy transfer density (bottom) for the representative sixfold case with $(a,b,c)=(10,0.95,0.8)$ (left) and the tenfold case with $(a,b,c)=(17,0.70,0.6)$ (right). The middle and bottom panels compare the dominant azimuthal mode with its two neighbouring modes.}\label{fig:energy}\end{figure}

The eigenfunctions permit a complementary energy-budget interpretation. With radial Reynolds stress $\tau=\tfrac12\operatorname{Re}(\hat u_r\hat u_\phi^*)$, the shear-production term is
\begin{equation}
 P=-2\pi\int r\,S(r)\,\tau(r)\,\dd r,
\end{equation}
and the disturbance kinetic energy is $E=\tfrac\pi2\int r(|\hat u_r|^2+|\hat u_\phi|^2)\dd r$. Viscous dissipation $D$ closes the budget $2\gamma E=P-D$. Existing calculations for representative $m=6$ and $m=10$ cases reproduce their eigenvalue growth rates from this budget to high accuracy (Fig.~\ref{fig:energy}). The result establishes consistency between growth and energy extraction from the mean shear; it does not, by itself, uniquely identify why one adjacent $m$ outruns another.

\subsection{Sensitivity to effective viscosity}
To test whether the selected sixfold and tenfold modes are artifacts of the adopted effective viscosity, we repeated the eigenvalue calculations for two representative backgrounds, $(a,b,c)=(10,0.7,0.6)$ and $(17,0.7,0.6)$, with $\nu=0,10^3,10^4,10^5\,\mathrm{m^2\,s^{-1}}$. For each viscosity we searched $3\leq m\leq16$ at $N=128$ and $192$ radial collocation points. The preferred mode remains $m=6$ for the first background and $m=10$ for the second, at both resolutions and all four viscosities. At $N=192$, increasing $\nu$ from zero to $10^5\,\mathrm{m^2\,s^{-1}}$ lowers the corresponding growth rates from $1.71\times10^{-5}$ to $1.70\times10^{-5}\,\mathrm{s^{-1}}$ (0.8 per cent), and from $2.82\times10^{-5}$ to $2.78\times10^{-5}\,\mathrm{s^{-1}}$ (1.4 per cent), respectively. This supports robustness of the two representative mode selections but does not establish viscosity independence across the entire parameter scan. The inviscid decagonal growth rate differs by about 0.65 per cent between the two resolutions, and the fourth-order viscous boundary treatment warrants further scrutiny. The chosen viscosity remains an effective model parameter, not a calibrated estimate of Saturnian atmospheric viscosity.

\section{Discussion}
\subsection{What the dimensionless scaling adds to previous studies}
\citet[their table 1]{Morales2011} already quantified a strong dependence of the nonlinear polygonal wavenumber on the peak curvature of a Gaussian jet: at fixed $U_0=125\,\mathrm{m\,s^{-1}}$, increasing their curvature parameter from $20$ to $100\times10^{-11}\,\mathrm{m^{-1}\,s^{-1}}$ changed the equilibrated wavenumber from $4$ to $7$. For a Gaussian profile the centre curvature magnitude is $U_0/L^2$, so the width dependence identified here is related to that established curvature dependence, rather than independent of it. The comparison is qualitative because their wavenumber is measured after nonlinear equilibration in a vertically resolved EPIC model, whereas ours maximises a linear growth rate. \citet[their figs 4 and 9]{Rostami2017} also mapped the fastest-growing wavenumber as jet position and curvature varied in a rotating shallow-water jet--vortex system. In their representative case (Section 4.1 and Fig. 8), adding the polar vortex left the fastest-growing mode at $m=6$ with nearly unchanged mode structure; the vortex was especially important for the subsequent nonlinear persistence. Thus the present calculations neither discover curvature-controlled mode selection nor establish that adding a vortex must shift the fastest-growing linear mode. The present result should not be interpreted as the first demonstration of either dependence. Its more restricted contribution is to organise the \emph{linear} preferred wavenumber across independently varied Gaussian jet widths and vortex parameters using the dimensionless combination $k_\phi L=mL/\Rj$.

At fixed $(b,c)$, the selected integer $m_*$ increases in steps as $a=\Rj/L$ increases, whereas $m_*/a$ varies much less. The six series give mean coefficients $C=0.526$--$0.637$ over $10\leq a\leq17$ (Table~\ref{tab:coeff}). The approximate factorisation
\begin{equation}
 m_*\simeq C(b,c)\,\frac{\Rj}{L}
 \label{eq:discussion_scaling}
\end{equation}
is therefore a useful descriptive reduction of the width scan: the radial width fixes the leading azimuthal length scale, while vortex properties shift the coefficient. This is a quantitative synthesis of known qualitative sensitivities, not a newly derived universal instability law.

The scaling has a directly interpretable wavelength form,
\begin{equation}
 \frac{\lambda_\phi}{L}=\frac{2\pi}{m_*L/\Rj}\simeq\frac{2\pi}{C(b,c)}\approx 9.9\text{--}11.9,
 \label{eq:wavelength}
\end{equation}
for the six measured series means. Thus the fastest-growing disturbances have azimuthal wavelengths of order ten Gaussian width parameters within the examined regime. Here $L$ is the standard deviation of the imposed Gaussian profile, not its full width at half maximum. The numerical factor is profile-dependent; it should not be transferred without qualification to differently defined jet widths.

\rev{\citet{Sommeria1989} obtained a characteristic wavelength $\lambda_\phi=\pi\sqrt{2}L_{\rm s}$ from linear theory for a $\mathrm{sech}^2(y/L_{\rm s})$ jet at Rayleigh--Kuo marginal stability. Using the full width at half maximum ($1.763L_{\rm s}$ for their profile and $2.355L$ for ours) to convert $L_{\rm s}$ to an equivalent Gaussian width $L$ gives $\lambda_\phi/L\simeq5.9$, compared with $9.9$--$11.9$ in the present study. The difference may reflect both the velocity profiles and the stability regimes. \citet{Niino1984} found that circular geometry affects the critical conditions for shear-layer instability and that dissipation influences the critical wavenumber of jets. They also observed finite-amplitude waves with wavenumbers different from those predicted for the fastest-growing linear modes.}

\subsection{How the polar vortex modifies mode selection}
The six-series survey also provides a controlled comparison of the vortex-radius ratio $b$ and relative amplitude $c$. For example, at $b=0.70$, the mean $C$ decreases from $0.619$ at $c=0.2$ to $0.526$ at $c=1.0$. The same qualitative tendency is found for $b=0.95$ (Table~\ref{tab:coeff}). Stronger vortex circulation therefore tends to favour smaller azimuthal wavenumbers at a fixed jet width in this model.

A simple diagnostic of this effect is the vortex contribution to the jet-centre shear, $S_{\rm v}^*$ (equation~\ref{eq:shear}). Its analytical dependence on $(b,c)$ makes it independent of $L$ for the chosen background profiles. The series-mean coefficients correlate strongly with $S_{\rm v}^*$ ($r\simeq0.990$), and equation~\eqref{eq:fit} summarises the six points with a straight line. This compact correlation connects the measured shift in the preferred wavelength to a familiar dynamical property of the mean flow.

Nevertheless, the fitted shear relation must not be read as a causal or universal predictor. The vortex modifies not only $S(\Rj)$ but also the radial variation of angular velocity and the background vorticity gradient $\zeta_0'(r)$, both of which enter the eigenvalue problem (equation~\ref{eq:eigen}). The present six-series scan does not vary local shear independently of those other properties. Consequently, it cannot establish whether local shear alone is sufficient to determine $C$. The fit is best regarded as an economical description of the sampled model family, and its quoted correlation is based on six non-independent-in-parameter-space series means.

\subsection{Physical interpretation and the energy budget}
The near constancy of $k_\phi L$ is consistent with a shear-instability picture in which the characteristic radial scale of the jet and the azimuthal scale of the disturbance remain coupled. In a locally narrow annulus, the azimuthal wavenumber is $k_\phi\simeq m/\Rj$; a radial velocity variation on scale $L$ then naturally suggests a dependence on the nondimensional product $k_\phi L$. This dimensional argument motivates the observed collapse, but it does not predict the numerical value of $C$ or its vortex dependence. Those remain outputs of the global eigenvalue problem.

The energy budget provides an independent consistency check on the interpretation as shear-driven growth. The production term $P=-2\pi\int rS\tau\,\dd r$ measures transfer from the prescribed mean circulation to the perturbation through Reynolds stress. The agreement of $2\gamma E$ with $P-D$ for the representative sixfold and tenfold modes supports the interpretation that the computed instabilities extract energy from the background flow. However, the energy-budget identity does not explain the ordering of neighbouring growth-rate branches by itself. A stronger mechanistic claim would require a systematic mode-by-mode comparison of the spatially resolved production and dissipation terms, which is outside the present scope.

\subsection{Implications for sixfold and tenfold patterns}
\rev{The present scaling provides a common framework for understanding the linear selection of sixfold and tenfold disturbances in polar jet--vortex systems. For configurations with similar scaling coefficients, the relative jet width $L/R_{\rm j}$ associated with the tenfold mode is approximately 60 per cent of that associated with the sixfold mode. More generally, the scaling gives}
{\color{black}\begin{equation}
 \frac{(L/R_{\rm j})_{10}}{(L/R_{\rm j})_6}\simeq\frac{6}{10}\frac{C_{10}}{C_6},
\end{equation}}
\rev{where $C_6$ and $C_{10}$ are the scaling coefficients for the respective vortex configurations. The recently reported southern decagon \citep{SanchezLavega2026} motivates a comparison of the jet widths and polar vortex profiles associated with Saturn's northern hexagon and southern decagon. The present scaling provides a quantitative basis for such comparisons and for future nonlinear simulations of polygonal patterns.}

{\color{black}
\subsection{Sensitivity to the planetary vorticity gradient}\label{sec:beta}
For a north-polar spherical approximation, $f=2\Omega\cos(r/R_{\rm S})$, so that $\dd f/\dd r\simeq-2\Omega r/R_{\rm S}^2$. We replace $\zeta_0'$ in equation~\ref{eq:eigen} by $\zeta_0'+\dd f/\dd r$, using $\Omega=1.64\times10^{-4}\,\mathrm{s^{-1}}$ and $R_{\rm S}=6.0\times10^7\,\mathrm{m}$. This is the leading-order $\gamma$-plane gradient of \citet{Rostami2017}. We isolate its effect in a planar non-divergent model without a finite deformation radius. The planetary contribution is shown in Fig.~\ref{fig:background_profiles}.
\begin{table}\centering\caption{\color{black}Planetary-vorticity sensitivity at $N=192$. Growth rates are in $10^{-5}\,\mathrm{s^{-1}}$. Subscripts $0$ and $\beta$ denote calculations without and with the planetary vorticity gradient, respectively. Percentage changes are calculated before rounding.}\label{tab:beta}\scriptsize\setlength{\tabcolsep}{3pt}\begin{tabular}{@{}lrrrrr@{}}\toprule
$(a,b,c)$ & $m_0$ & $m_\beta$ & $\gamma_0$ & $\gamma_\beta$ & $\Delta\gamma$ (\%)\\\midrule
(10,0.70,0.60) & 6 & 6 & 1.70 & 1.68 & -1.1 \\
(10,0.95,1.00) & 5 & 6 & 1.67 & 1.65 & -1.3 \\
(17,0.70,0.60) & 10 & 10 & 2.78 & 2.77 & -0.4 \\
\bottomrule\end{tabular}\end{table}
Table~\ref{tab:beta} summarises the effects of the planetary vorticity gradient on the preferred wavenumbers and their growth rates. The representative sixfold and tenfold modes retain their preferred wavenumbers, with growth-rate reductions of 1.1 and 0.4 per cent, respectively. The near-degenerate case $(a,b,c)=(10,0.95,1.0)$ changes from $m=5$ to $m=6$. These selections agree at $N=128$ (search $2\le m\le30$) and $N=192$ (search $3\le m\le16$). For the two representative backgrounds, moving the inner boundary to 200 or 800 km also preserves the preferred mode at both resolutions. The planetary vorticity gradient has little effect on the growth rates in these examples but can shift the preferred mode near a transition.
}

\subsection{Scope, numerical robustness and limitations}

The numerical convergence tests support the preferred wavenumbers at 18 representative combinations of $(a,b,c)$, and the corresponding growth rates change by less than $6.2\times10^{-6}$ in relative terms between the two highest tested resolutions for the compared branches. They do not amount to an exhaustive high-resolution validation of every transition boundary in the six-series scan. Near-degenerate neighbouring modes, including the identified case $(a,b,c)=(10,0.95,1.0)$, warrant particular caution because small parameter changes can change the preferred integer $m$.

The physical model is also intentionally limited. It is a planar, linear, barotropic calculation with a prescribed, externally maintained or frozen axisymmetric velocity field, effective finite viscosity and idealised radial boundary conditions. The inner boundary excludes the pole, and \rev{its location sensitivity has been tested only for the two representative backgrounds described above.} The finite wavenumber search ($3\leq m\leq16$ for the baseline six-series scan) does not rule out all possible modes outside the search range. It omits spherical curvature, stratification, vertical structure, an explicitly modelled forcing mechanism, and nonlinear equilibration. Moreover, the parameter choices have not been obtained by fitting a unique observed Saturnian wind profile. These simplifications are useful for isolating scaling behaviour, but they restrict quantitative extrapolation to Saturn. Future nonlinear and more realistic models would be needed to test whether the selected linear wavelength survives saturation and to establish observational relevance. The present paper instead concentrates on the measurable, numerically checked linear scaling.

\section{Conclusions}
We have investigated azimuthal mode selection in an idealised polar jet--vortex circulation using a viscous barotropic eigenvalue problem. Our linear barotropic eigenvalue calculations reveal that sixfold and tenfold disturbances emerge as the fastest-growing modes in distinct regions of the jet-vortex parameter space. Narrowing the Gaussian jet produces a stepwise increase in the preferred azimuthal wavenumber. Remarkably, the dimensionless product $m_{*}L/R_{j}$ remains approximately constant for fixed vortex parameters. Across the investigated vortex configurations, this scaling coefficient $C(b,c)$ ranges from 0.53 to 0.64, strongly correlating with the vortex contribution to the jet-centre shear.
Representative convergence tests support the numerical robustness of the selected modes, while perturbation energy-budget analysis supports their interpretation as shear-driven instabilities.

The added value relative to earlier jet-instability studies is a compact quantitative characterisation of how the preferred linear wavenumber scales with jet width and how a polar vortex modifies that scaling. The empirical scaling identified here provides a quantitative framework for future nonlinear simulations aimed at testing whether the linearly preferred modes survive nonlinear saturation and develop into persistent polygonal patterns.

\section*{Acknowledgements}
S. Furusawa is supported by a Grant-in-Aid for Scientific Research (Grant Nos. 25H01273 and 26K07073). Numerical computations were performed in part on a PC cluster at the Center for Computational Astrophysics of the National Astronomical Observatory of Japan.
\section*{Data availability}
The source code and data underlying this article will be made available upon reasonable request to the corresponding author.

\bibliographystyle{mnras}
\bibliography{example}

\bsp
\label{lastpage}
\end{document}